\documentclass[journal,twoside]{IEEEtran}
\usepackage[T1]{fontenc}
\usepackage[usenames]{color}
\usepackage{epsfig}
\usepackage{graphics}
\usepackage{amsmath}
\usepackage{amssymb}
\usepackage{multirow}
\usepackage{cite}
\usepackage{array}
\usepackage{pslatex} 
\usepackage{url}
\usepackage{caption}
\usepackage{subcaption}
\usepackage{lineno}
\usepackage{graphicx}  
\usepackage{setspace}
\usepackage{tikz}
\usepackage{hhline}
\usepackage{mathtools}
\usepackage[letterpaper]{geometry} 

 \newcommand{\flogo}{\includegraphics[height=18pt]{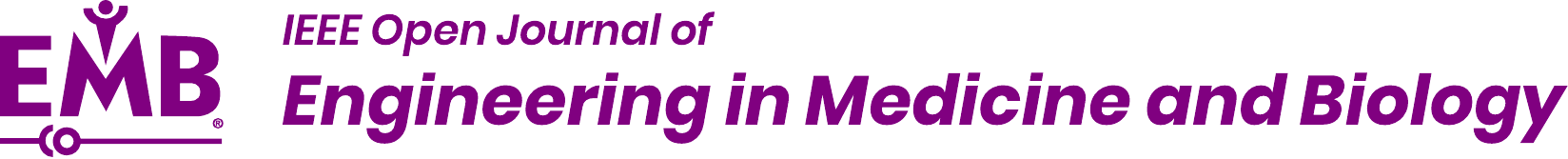}
 }
\usepackage[english]{babel}
\usepackage[utf8]{inputenc}
\usepackage{fancyhdr}

\usepackage{orcidlink}

\usepackage{float}
\usepackage{cleveref} 
\creflabelformat{equation}{#2(#1)#3}
\crefformat{equation}{#2(#1)#3}
\Crefformat{equation}{Equation~#2(#1)#3}
\crefname{figure}{Fig.}{Figs.}
\Crefname{figure}{Fig.}{Figs.}
\crefname{table}{Table}{Tables}
\Crefname{table}{Table}{Tables}
\usepackage{booktabs}
\usepackage{glossaries}
\glsdisablehyper
\hypersetup{hidelinks} 
\usepackage{amsmath}
\usepackage{amsbsy}
\usepackage{bm}
\usepackage{lmodern} 
\usepackage{capt-of}

\newcommand{\V}[1]{\boldsymbol{#1}}	
\newcommand{\M}[1]{\mathbf{#1}}		
\newcommand{\Fr}[1]{\mathcal{#1}}	
\newcommand{\Vu}[1]{\hat{\V{#1}}}	
\newcommand{\supFr}[2]{\prescript{\Fr{#1}}{}{#2}} 
\newcommand{\FrV}[2]{\supFr{#1}{\V{#2}}} 		
\newcommand{\FrVu}[2]{\supFr{#1}{\Vu{#2}}} 	
\newcommand{\FrM}[2]{\supFr{\Fr{#1}}{\M{#2}}}		
\newcommand{\RM}[3]{\FrM{#1}{\M{#2}}_{\Fr{#3}}}		

\newcommand{\mat}[1]{\M{#1}}
\renewcommand{\vec}[1]{\V{#1}}

\newacronym{ct}{CT}{computed tomography}
\newacronym{ekf}{EKF}{extended K<alman filter}
\newacronym{esekf}{ES-EKF}{error-state extended Kalman filter}
\newacronym{imu}{IMU}{inertial measurement unit}
\newacronym{lms}{LMS}{lateral mass screws}
\newacronym{mcu}{MCU}{microcontroller}
\newacronym{ned}{NED}{north-east-down}
\newacronym{rmse}{RMSE}{root mean square error}
\newacronym{ros}{ROS}{Robot Operating System}

\newcommand{\quat}{\vec{q}}
\newcommand*{\tran}{^\mathsf{T}}

\newcommand{\north}{{\vec{e}_x}}
\newcommand{\east}{{\vec{e}_y}}
\newcommand{\down}{{\vec{e}_z}}

\DeclareMathOperator{\meanrot}{meanrot}

\DeclareMathOperator{\RMSE}{RMSE}

\renewcommand{\vec}[1]{\bm{#1}}            
\providecommand{\mat}{}\renewcommand{\mat}[1]{\bm{#1}} 
\newcommand{\uvec}[1]{\Vu{#1}}          
\providecommand{\tran}{}\renewcommand{\tran}{^{\mathrm{T}}}

\providecommand{\north}{}\renewcommand{\north}{\Vu{n}_1}
\providecommand{\east}{}\renewcommand{\east}{\Vu{n}_2}
\providecommand{\down}{}\renewcommand{\down}{\Vu{n}_3}
\newcommand{\RNB}[1]{\RM{N}{R}{B}\left(#1\right)} 
\newcommand{\RBN}[1]{\RM{B}{R}{N}\left(#1\right)}
\newcommand{\RNH}{\RM{N}{R}{H}}
\newcommand{\RHN}{\RM{H}{R}{N}}
 
\providecommand{\quat}{}\renewcommand{\quat}{\vec{q}}

\newcommand{\idxacc}{\mathrm{acc}}
\newcommand{\idxmag}{\mathrm{mag}}

\begin{document}
%
\title{\textcolor{violet}{Inertial Sensor-Based Estimation of Vertebral Orientation Changes for Image-Guided Spinal Surgery\vspace{0.25cm}}}

\author{Tim~Redick~\orcidlink{0000-0001-5719-297X}, Christina~Kohler~\orcidlink{0009-0009-7067-2658}, Tanner~Jones~\orcidlink{0009-0003-9310-158X}, Thomas~Hornig~\orcidlink{0009-0009-9142-1591},  
Maximilian~Praster~\orcidlink{0000-0002-6346-0253}, 
Hans~Clusmann~\orcidlink{0000-0001-8258-9346}, Heike~Vallery~\orcidlink{0000-0002-0305-398X}, Maike~Stemmler\textsuperscript{*}\orcidlink{0000-0002-1952-1354}, Christian~Blume\orcidlink{0000-0001-8498-768X}
\thanks{Manuscript submitted \today. This work was funded by the Federal Ministry of Education and Research (BMBF) and the Ministry of Culture and Science of the German State of North Rhine-Westphalia (MKW) under the Excellence Strategy of the Federal Government and the Länder. Additional funding was provided by the German Federal Ministry of Research, Technology and Space (BMFTR) under the Alexander von Humboldt Foundation, and conceptual support was provided by the BMFTR under the Robotics Institute Germany (RIG).
	\par T.~Redick, C.~Kohler, T.~Jones, T.~Hornig and M.~Stemmler\textsuperscript{*} are with the Institute of Automatic Control, RWTH Aachen University, Germany. 
    H.~Vallery is with the Institute of Automatic Control, RWTH Aachen University, Germany, and with the Faculty of Mechanical Engineering, Delft University of Technology, Delft, The Netherlands, and also with the Department of Rehabilitation Medicine at Erasmus MC, The Netherlands. 
    M.~Praster, H.~Clusmann and C.~Blume are with the Neurosurgery Clinic, Uniklinik RWTH Aachen, Germany.
    \par\textsuperscript{*}Corresponding author: Maike Stemmler, Institute of Automatic Control, RWTH Aachen University, Campus-Boulevard 30, 52074 Aachen, Germany (correspondence e-mail: m.stemmler@irt.rwth-aachen.de).
    \par C.~Blume and M.~Stemmler contributed equally to this work and share senior authorship. 
}}


\maketitle\thispagestyle{fancy}

\begin{abstract}
\textit{Goal:} The aim of this work is a proof of concept for vertebra displacement detection during \gls{ct}-based spinal surgery to reduce risks of complications and serious injuries.\\
\textit{Methods:} We propose an online estimation scheme for changes in vertebrae orientation.
An \glsentrylong{imu}\glsreset{imu} and a \glsentrylong{mcu}\glsreset{mcu} are attached to the spinous process of the operated vertebrae. Using a zero-heading \gls{esekf}, we estimate the angular displacement of two vertebrae. We evaluated the concept experimentally using an anatomical model of the cervical spine.\\
\textit{Results}: 
Across both vertebrae and multiple test trials, the maximum \glspl{rmse}\glsreset{rmse} were \ensuremath{0.205^{\circ}} for roll, \ensuremath{0.087^{\circ}} for pitch, and \ensuremath{0.378^{\circ}} for yaw.\\
\textit{Conclusions}: The results demonstrate that the approach can estimate changes in vertebral pitch and roll in a cervical spine phantom, suggesting its potential for intraoperative monitoring during spinal surgery. The virtual magnetometer limits yaw drift and attenuates sustained yaw changes.
\end{abstract}


\IEEEpeerreviewmaketitle

\textbf{\textit{Impact Statement:} This proof of concept demonstrates the feasibility of accurate detection of vertebral angular displacement. The results highlight the potential to reduce injury risks of \gls{ct}-based spinal surgery.\glsreset{ct}}

\section{INTRODUCTION}

Dorsal fixation of the cervical spine is indicated for degenerative, traumatic, infectious, and neoplastic diseases when increased spinal stability, decompression of the spinal cord, or correction of spinal alignment is required.

Accurate screw placement remains a major challenge in posterior cervical fixation.
To date, \gls{lms} remain the most frequent technique to achieve a rigid fixation of the subaxial cervical spine \cite{vaccaroEditorialPedicleLateral2010,amhaz-escanlarProposalNewTrajectory2018}.
Cervical pedicle screws, particularly at C2 and C7, offer superior biomechanical stability but leave even smaller safety margins \cite{tukkapuramReviewHistoricalEvolution2019a}.
Both techniques carry a high risk of injury because of the close proximity of critical anatomical structures, including the spinal cord, vertebral arteries, and nerve roots.
Injury to these structures can have devastating neurological consequences, including cerebral infarction due to vertebral artery injury and tetraplegia due to cervical spinal cord injury.
In a multicenter analysis of more than 15{,}000 cervical spine surgeries, iatrogenic vertebral artery injury occurred in \ensuremath{1.35\,\mathrm{\%}} of posterior C1--C2 fixations and \ensuremath{0.20\,\mathrm{\%}} of subaxial posterior fixations, with screw insertion being the most common mechanism \cite{lee2019vai}.

Without navigation, reported rates of critical pedicle breaches or screw-related complications of cervical pedicle screws vary widely, from \ensuremath{6.7\,\mathrm{\%}} with a free-hand technique in a clinical series \cite{kotani2003improved} up to \ensuremath{65.5\,\mathrm{\%}} with placement based on surface landmarks in a cadaveric study \cite{ludwig2000placement, tukkapuramReviewHistoricalEvolution2019a}.
Due to the introduction of spinal navigation systems (image guidance) and intraoperatively acquired images (\gls{ct} scans or 3D fluoroscopy), the accuracy of screw implantation was improved \cite{hechtAccuracyWorkflowNavigated2016,hechtIntraoperativeComputedTomography2018,bertramAccuracyIntraoperativeComputed2021,bertramIntraoperativeComputedTomography2021}.
These studies report successful screw placements in more than \ensuremath{90\,\mathrm{\%}} of the cases.
However, a recent meta-analysis found no accuracy benefit of navigation for cervical pedicle screws compared with non-navigated placement \cite{bindels2023cps}, suggesting that factors limiting navigation accuracy in the highly mobile cervical spine deserve attention.

Because repeated imaging exposes both the patient and the surgical team to ionizing radiation, current gold standard marker-based systems rely on intermittent \gls{ct} scans, typically performed at the beginning of the procedure and for final verification of implant placement \cite{Helm2015}.
During the procedure, an optical tracking system continuously tracks the surgical instruments and a reference array and superimposes their positions onto the acquired \gls{ct} images in real time to guide screw placement.
However, these images represent the anatomy only at the time of acquisition, and navigation remains accurate only as long as the spatial relation between the reference array and the operated vertebra is unchanged.

In posterior cervical procedures, the reference array is typically attached either to the Mayfield head holder or to a spinous process clamp \cite{wallace2020navigation}. With a head-holder reference, any motion between the skull and cervical spine remains undetected. With a spinous-process reference, accuracy depends on the distance to the instrumented level: in CT-navigated cervical pedicle screw placement, misplacement increased from \ensuremath{6.2\,\mathrm{\%}} at the registered level to \ensuremath{50\,\mathrm{\%}} three levels away, correlating with cervical range of motion \cite{tauchi2013correlation}. Loosening or displacement of the reference tracker causes a drift of the navigation map that can lead to screw malpositioning, and CT-based navigation cannot account for changes in spinal alignment that occur after image acquisition \cite{tukkapuramReviewHistoricalEvolution2019a}. Intraoperative vertebral body tracking revealed displacements of up to \ensuremath{14.8\,\mathrm{mm}} during pedicle screw insertion as well as respiratory motion \cite{mularski2009ivebot}.
Consequently, surgeons may misjudge the position of the surgical instruments relative to critical anatomical structures, increasing the risk of patient injury.

Currently, surgeons verify navigation accuracy periodically by comparing the displayed instrument position with anatomical landmarks \cite{Helm2015} and re-register the system if deviations occur \cite{wallace2020navigation}. This manual verification is intermittent, depends on landmark visibility and clinical experience, and cannot continuously detect changes in vertebral orientation. In minimally invasive approaches, suitable landmarks are often not exposed at all. Repeated intraoperative imaging interrupts the surgical workflow and increases patient exposure, as navigated procedures already deliver approximately threefold higher patient doses than fluoroscopy-guided procedures \cite{bratschitsch2019radiation}.
This limitation becomes even more critical for robotic systems, which execute a planned trajectory relative to the registered anatomy; skiving and reference frame movement are recognized failure modes \cite{antonacci2024robotic}.
Electromagnetic vertebral body tracking has been proposed to address this problem \cite{mularski2009ivebot}, but electromagnetic fields are susceptible to ferromagnetic distortions in the operating room \cite{renInvestigationAttitudeTracking2012}.
Continuous, vertebra-level monitoring of orientation changes could indicate when navigation accuracy is compromised and re-registration is required, rather than relying on routine re-scanning.

\Gls{imu}-based orientation tracking could provide this information without requiring a continuous optical line of sight \cite{Saraf2023}.
Orientation estimation algorithms fuse accelerometer, gyroscope, and typically magnetometer measurements, either with complementary filters such as the Mahony and Madgwick filters \cite{mahonyNonlinearComplementaryFilters2008, madgwickEstimationIMUMARG2011, laidigVQFHighlyAccurate2023} or with Kalman filters, which provide a probabilistic framework at higher computational cost and can yield more precise estimates \cite{Nowicki2015}.
The quaternion-based \gls{esekf} proposed by Sol\`{a} et al. avoids the singularities of Euler-angle formulations and reduces linearization errors by linearizing an error state that remains close to zero \cite{solaQuaternionKinematicsErrorstate2012}.

Previous studies have investigated \gls{imu}-based tracking in surgical environments.
In spinal fixation surgeries, IMU-assisted angle correction of the instrument improves the screw positioning \cite{Baba2020, Oh2015}.
To avoid impeding surgical procedures by a required line of sight of optical systems, Kabuye et al. tracked the motion of scalpels during surgeries using \glspl{imu} \cite{kabuyeTrackingScalpelMotions2022}.
Estimating the heading of an \gls{imu}, i.e., its rotation about the gravity vector, requires an additional sensor signal, typically a magnetometer.
In operating scenarios, ferromagnetic materials and electromagnetic devices distort this field and make it unreliable \cite{renInvestigationAttitudeTracking2012}. For this reason, Kabuye et al. avoided placing the \gls{imu} close to ferromagnetic equipment.
Other approaches fuse other signals, such as optical markers, and deliberately ignore the magnetometer to track surgical equipment with high precision and rate \cite{pflugiAugmentedMarkerTracking2018, enayatiQuaternionBasedUnscentedKalman2015}.

This work investigates the feasibility of using a compact, low-cost \gls{imu}-based sensor platform to estimate vertebral orientation changes as a basis for future intraoperative monitoring of navigation integrity.
Accordingly, we introduce a quaternion-based \gls{esekf} algorithm for angular displacement of vertebrae. To avoid unreliable magnetometer measurements, the filter assumes that the vertebrae do not rotate about the vertical during the procedure. A zero-heading pseudo measurement constrains the otherwise unobservable heading and limits gyroscope-induced drift. We experimentally evaluate the approach on a phantom spine and compare to optical tracking.


We first introduce the orientation estimation concept and describe how the \gls{esekf} combines \gls{imu} accelerometer and gyroscope readings with a virtual heading measurement. We then describe filter calibration and tuning, alignment with the optical reference, and the experimental setup and evaluation procedure. Finally, we present and discuss the results.

\section{MATERIALS AND METHODS}
\vspace{\baselineskip}
\subsection{Orientation Estimation Concept}
Soft-tissue attachments of the spine, including ligaments, intervertebral discs, facet joints, and muscles, constrain vertebral motion to a specific path and make the motion predominantly orientational rather than translational \cite{mccombe_biomechanics_motion_preservation}. We therefore focus on estimating the orientational components of vertebral motion. For the considered motion, we expect the dominant orientational components to occur around axes aligned with the longitudinal and lateral directions of the spine, rather than around the vertical. 

Heading estimation, i.e., orientation relative to the gravitational axis, is particularly challenging because it typically relies on magnetometer measurements. However, magnetometer measurements can become unreliable near electromagnetic devices, which are commonly present during surgery. Therefore, we designed the algorithm to estimate the \gls{imu} orientation without magnetometer measurements. A virtual magnetometer limits long-term drift by drawing the heading estimate toward its initial value, while gyroscope measurements capture short-term heading changes. Consequently, we expect the largest orientation errors around the gravity axis compared to the longitudinal and lateral spine directions.

The \gls{esekf} estimates the orientation quaternion and the gyroscope bias. It propagates the orientation using bias-corrected gyroscope measurements and updates the estimate using accelerometer data and a virtual magnetometer measurement. Supplementary Section~S2 defines the filter notation and provides the full prediction and
update equations.

\subsection{Virtual Heading Measurement}

The virtual magnetometer is a zero-heading pseudomeasurement that constrains yaw drift without data from a physical magnetometer. During image-based spinal surgery, the patient's pose is typically kept fixed, so we assume that the vertebrae do not rotate about the vertical axis $\down$. We impose this assumption as a virtual magnetometer measurement $\FrV{B}{z}_{\idxmag,k+1}$ that draws the heading estimate towards its initial value, at which $\uvec{b}_1$ points north. It acts only on the rotation around the global $\down$ axis and preserves the orientation components around the longitudinal and lateral spine axes. 

Our notation follows Vallery and Schwab \cite{Vallery2022AdvancedDynamics}. Let $\Fr{N}$ denote the inertial \gls{ned} triad with north, east, and down unit vectors $\north$, $\east$, and $\down$, respectively. Let $\Fr{B}$ denote the \gls{imu}-fixed triad, with first axis $\Vu{b}_1$. The rotation matrix $\RNB{\quat}$ maps vector components from $\Fr{B}$ to $\Fr{N}$. The quaternions $\quat_k^+$ and $\quat_{k+1}^-$ denote the corrected orientation at step $k$ and the predicted orientation at step $k+1$, respectively. 

To represent the estimated heading, we construct a triad $\Fr{H}$. Its first axis is the normalized horizontal projection of the first \gls{imu} axis, computed using the corrected orientation $\quat_k^+$.For all auxiliary vectors referring to the correction at time step $k+1$, we omit their time indices for readability. With $\FrVu{N}{b}_1 = \RNB{\quat_k^+}\,\FrVu{B}{b}_1$, the projected vector $\vec{a}$ and the unit vectors $\uvec{h}_1$, $\uvec{h}_2$, $\uvec{h}_3$ of $\Fr{H}$ read
\begin{align}
    \FrV{N}{a}
    &=
    \FrVu{N}{b}_1
    -
    \left( \FrVu{N}{b}_1 \cdot \FrVu{N}{n}_3 \right)
    \FrVu{N}{n}_3 ,
    \label{eq:heading_projection_x}
    \\
    \FrVu{N}{h}_1
    &=
     \frac{\FrV{N}{a}}{\lvert \FrV{N}{a} \rvert},
    \qquad
    \FrVu{N}{h}_2
    =
    \FrVu{N}{n}_3 \times \FrVu{N}{h}_1,
    \qquad
    \FrVu{N}{h}_3
    =
    \FrVu{N}{n}_3.
    \label{eq:heading_basis}
\end{align}
These unit vectors form the columns of the rotation matrix from $\Fr{H}$ to $\Fr{N}$,
\begin{equation}
    \RNH
    =
    \begin{bmatrix}
        \FrVu{N}{h}_1 &
        \FrVu{N}{h}_2 &
        \FrVu{N}{h}_3
    \end{bmatrix}.
    \label{eq:heading_rotation}
\end{equation}
For a heading angle $\psi$ of $\Vu{b}_1$, measured from $\north$ about $\down$, the first column of $\RHN=\RNH\tran$ is \begin{equation}
\FrVu{H}{n}_1=\RHN\,\FrVu{N}{n}_1 = [\cos\psi \;\; -\sin\psi \;\; 0]\tran.
\end{equation}
The predicted virtual magnetometer measurement is $\FrV{B}{h}_{\idxmag,k+1}^{-} = \RBN{\quat_{k+1}^{-}}\,\FrVu{N}{n}_1$.

We choose the virtual measurement $\FrV{B}{z}_{\idxmag,k+1}$ so
that the innovation
\begin{equation}
    \RNB{\quat_{k+1}^-}
    \left(
        \FrV{B}{z}_{\idxmag,k+1} - \FrVu{B}{h}_{\idxmag,k+1}^-
    \right)
    = 
    \begin{bmatrix}
        -\cos\psi \\ \sin\psi \\ 0
    \end{bmatrix}    
    \label{eq:virtual_mag_constraint}
\end{equation}
expressed in $\Fr{N}$, has the negated components of $\FrVu{H}{n}_1$ resulting in a yaw correction that opposes small deviations from zero heading. 

\subsection{Calibration and Tuning}
\label{sec:parameter_tuning}
We initialize the filter with the orientation $\quat_0$ that corresponds to a rotation of $-90^\circ$ about $\north$, such that $\uvec{b}_1$ points north, $\uvec{b}_2$ points up, and $\uvec{b}_3$ points east. This initial orientation also fixes the reference heading of the virtual magnetometer measurement. We do not tune the initial gyroscope bias $\FrV{B}{b}_{\omega,0}$ or the initial error-state covariance.

The remaining tunable elements are the covariance matrices $\mat{Q}$ for the process and $\mat{V}$ for the measurement noise. We neglect the off-diagonal elements of the covariance matrices to reduce the number of tunable variables. The first half of the process noise parameters, denoted by the subscript $\theta$, quantifies the noise expected during the integration of the angular rate along $\north$, $\east$, and $\down$.
The second half, denoted by the subscript $b$, similarly quantifies the noise of the gyroscope bias process.
 
We calculate the accelerometer variances $V_{\idxacc,1}$, $V_{\idxacc,2}$, and $V_{\idxacc,3}$ as the variances of the static offline measurement at rest. For the virtual magnetometer, we introduce a single parameter $V_{\idxmag}$, which we tuned alongside the process-noise covariance $\mat{Q}$ using pattern search optimization. We therefore have a total of seven tuned parameters. 

The filter operated at \ensuremath{120.48\,\mathrm{Hz}}. The initial conditions and filter parameters used for C3 and C7 are listed in Table~SI in Supplementary Section~S3.

\subsection{Alignment of Orientation Trajectories}
Since the optical tracking system and the \gls{esekf} express orientations in different triads, we must align them for the quantitative evaluation.
Besides the triads $\Fr{N}$ and $\Fr{B}$, we use the marker-fixed triad $\Fr{M}$ and the camera-fixed triad $\Fr{C}$ of the optical tracking system, which measures the marker orientations $\FrV{C}{q}_k\RM{}{}{M}$ at time step $k$.
Aligning these triads is based on a two-step procedure.

First, we find the rotation $\FrV{M}{q}\RM{}{}{B}$ that aligns the ground truth measurements in the marker triad $\Fr{M}$ to the local \gls{imu} triad $\Fr{B}$ using the method proposed by Lee et al. \cite{leeQuaternionBasedLocalFrame2018}.
This method uses the angular velocities measured by the gyroscope and angular velocities from a time-discrete differentiation of the marker orientations.
It aligns the triads by using a Levenberg--Marquardt optimization on a separate calibration trial.
With $\FrV{M}{q}\RM{}{}{B}$, the ground truth \gls{imu} orientation in $\Fr{C}$ is
\begin{equation}
    \FrV{C}{q}_k\RM{}{}{B} = \FrV{C}{q}_k\RM{}{}{M} \otimes \FrV{M}{q}\RM{}{}{B}.
\end{equation}
Here, $\otimes$ denotes quaternion multiplication.

Second, we align the camera triad $\Fr{C}$ to the inertial triad $\Fr{N}$ in which we estimate the \gls{imu}'s attitude.
Specifically, we want to find the constant quaternion $\FrV{N}{q}\RM{}{}{C}$ that transforms the ground truth from $\Fr{C}$ to $\Fr{N}$ at any time step,
\begin{equation}
    \FrV{N}{q}_k\RM{}{}{B} = \FrV{N}{q}\RM{}{}{C} \otimes \FrV{C}{q}_k\RM{}{}{B} ,
\end{equation}
where $\FrV{N}{q}_k\RM{}{}{B}$ corresponds to the \gls{esekf} estimate $\quat_k^+$.
To be less susceptible to the noise of single measurements, we average over the time steps $k = k_0, \dots, k_T$ with the MATLAB function $\meanrot$,
\begin{multline}
    \FrV{N}{q}\RM{}{}{C} = \meanrot \\\left( \left[ \FrV{N}{q}_{k_0}\RM{}{}{B} \otimes  \left(\FrV{C}{q}_{k_0}\RM{}{}{B}\right)^{*}, \dots, \FrV{N}{q}_{k_T}\RM{}{}{B} \otimes \left(\FrV{C}{q}_{k_T}\RM{}{}{B}\right)^{*} \right] \right),
\end{multline}
where $\bullet^{*}$ denotes the quaternion conjugate and $k_T$ the final sample index of the time series used for alignment. We ignore the first \ensuremath{10\,\mathrm{\%}} of the time series in this average, i.e., $k_0 = \lceil k_T/10 \rceil$, to account for the convergence of the filter.

\subsection{Experimental Setup and Protocol}
\begin{figure}[htb]
    \centering
    \includegraphics[width=8.5cm]{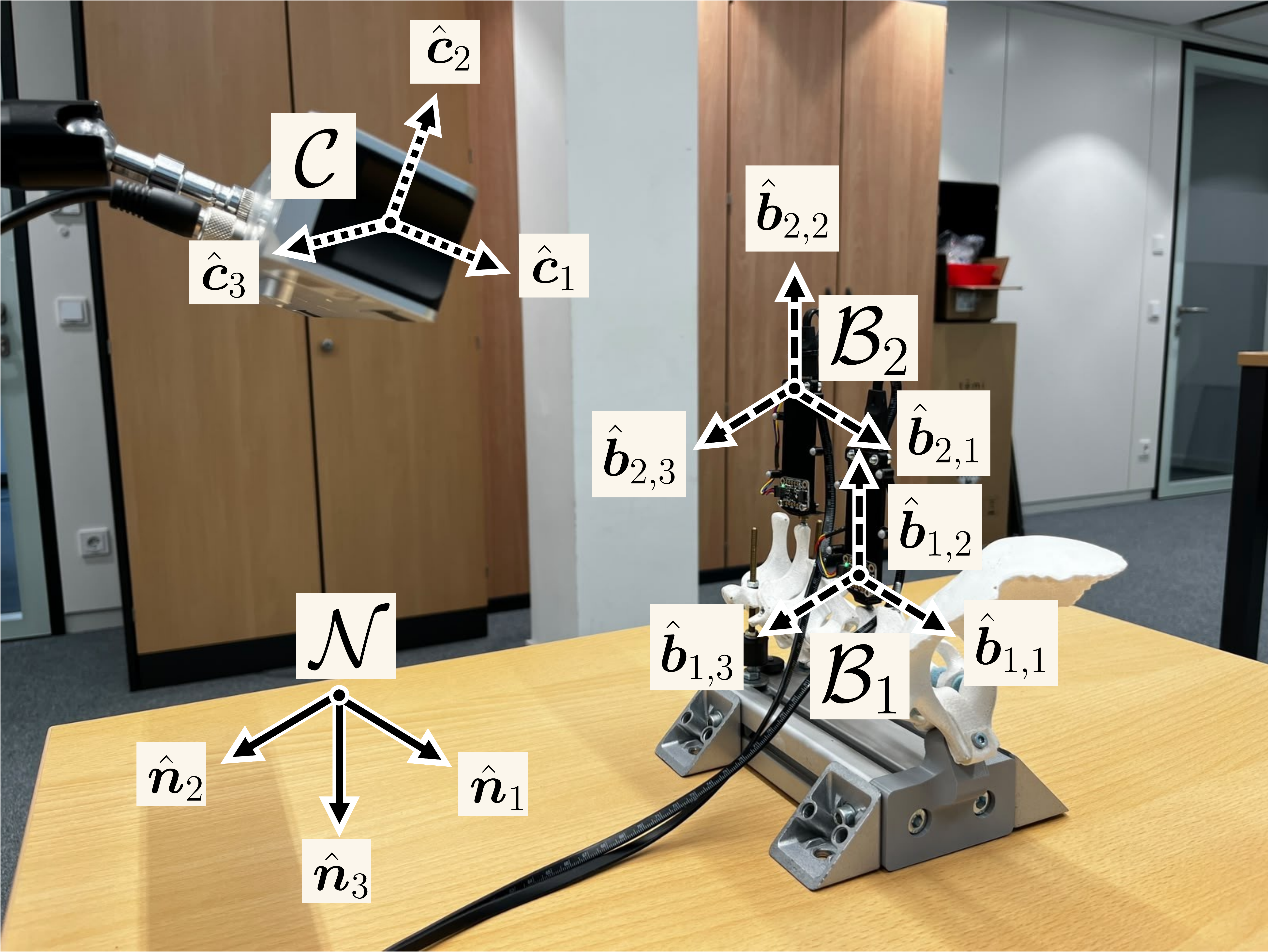}
    \caption{Experimental setup with the cervical spine phantom, the two measurement platforms, and the optical tracking system. The \gls{imu} triads $\Fr{B}_1$ and $\Fr{B}_2$ (dashed) belong to the platforms on C3 and C7, respectively. The triad $\Fr{C}$ (dotted) denotes the camera triad of the optical tracking system. For each \gls{imu}, the inertial \gls{ned} triad $\Fr{N}$ (solid) is defined by its initial orientation.}
    \label{fig:phantom}
\end{figure}

We evaluated the proposed approach using an LD9391.8.9 cervical spine phantom from \emph{SYNBONE AG} (Zizers, Switzerland) mounted on a standard desk (\cref{fig:phantom}). We secured one measurement platform to each of vertebrae C3 and C7 for motion tracking. A detailed description of the measurement platform and the data acquisition is provided in the Supplementary Materials~S1.

With this setup, we recorded one static trial, one calibration trial, and five test trials of \ensuremath{5\,\mathrm{min}} each. The platform remained at rest during the static trial. During the calibration and test trials, a member of the research team manually applied loads to the articular surfaces of both vertebrae to mimic loading during pedicle screw placement and induce changes in vertebral orientation that could be tracked with an optical tracking system. As the applied forces were not measured, their magnitude relative to intraoperative loads remains unknown. An optical tracking system tracked reflective markers attached to each platform to provide reference measurements.

\subsection{Performance Evaluation}

We used the static trial to determine the accelerometer variances, the accelerometer bias, and the initial gyroscope bias. In the calibration trial, we determined the rotation between the marker and \gls{imu} triads and tuned the filter parameters separately for each vertebra. We then evaluated the algorithm on the five test trials using the calibrated settings.

For each test trial and vertebra, we quantified the agreement between the estimated and optically tracked roll, pitch, and yaw angles using the \gls{rmse}. We computed the \gls{rmse} over the full trial and separately after excluding the first \ensuremath{5\,\mathrm{s}} to assess the effect of initial filter convergence.

\section{RESULTS}
\begin{figure*}[!t]
    \centering
    \includegraphics[
        width=\linewidth,
        keepaspectratio
    ]{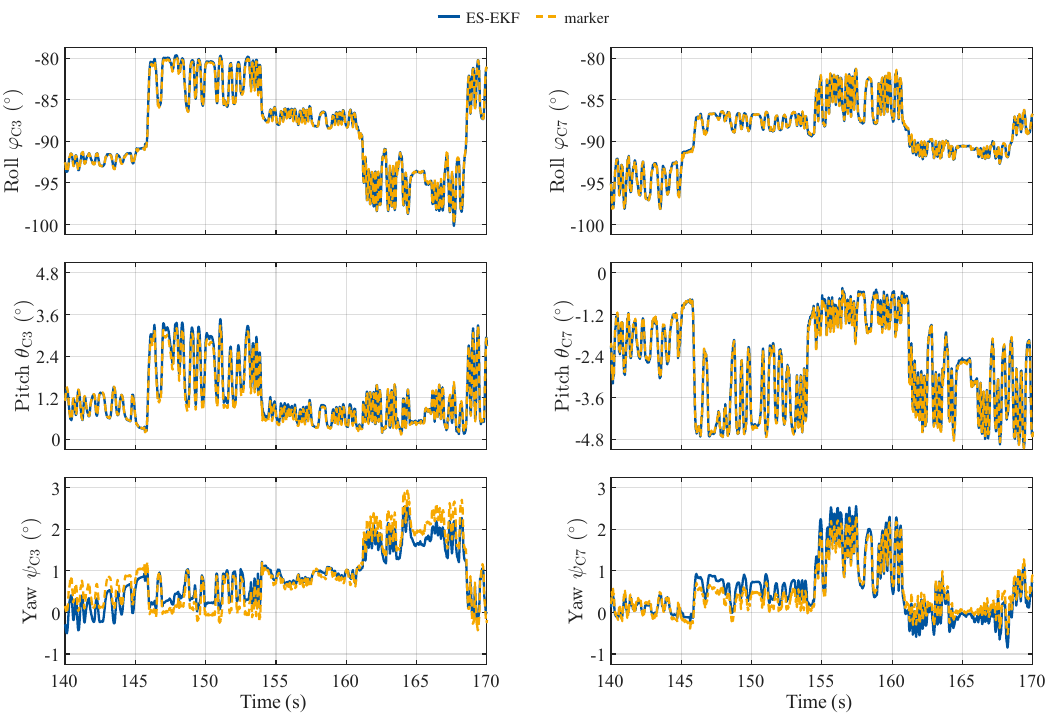}
    \caption{Segment of \ensuremath{30\,\mathrm{s}} of trial 5 illustrating
    the orientation estimates of both systems. The dashed yellow
    line represents the optical tracking system and the solid blue
    line represents the \gls{esekf} system. The results show each
    Euler angle across vertebrae C3 (left) and C7 (right).}
    \label{fig:euler}

    \par\medskip

    \begingroup
    \captionof{table}{\glspl{rmse} of the \gls{esekf} per Euler angle
    for all test trials. Columns labeled \ensuremath{>5\,\mathrm{s}} exclude
    the first five seconds of each trial.}
    \label{tab:results_rmse_all}

    \renewcommand{\arraystretch}{1.3}
    \begin{tabular}{c ccc ccc ccc ccc}
        \toprule
        & \multicolumn{6}{c}{$\RMSE\;({}^{\circ})$}
        & \multicolumn{6}{c}{$\RMSE(\ensuremath{>5\,\mathrm{s}})\;({}^{\circ})$} \\
        \cmidrule(lr){2-7} \cmidrule(lr){8-13}
        & \multicolumn{3}{c}{C3} & \multicolumn{3}{c}{C7}
        & \multicolumn{3}{c}{C3} & \multicolumn{3}{c}{C7} \\
        \cmidrule(lr){2-4} \cmidrule(lr){5-7}
        \cmidrule(lr){8-10} \cmidrule(lr){11-13}
        Trial
        & $\varphi\;$ & $\theta\;$ & $\psi\;$
        & $\varphi\;$ & $\theta\;$ & $\psi\;$
        & $\varphi\;$ & $\theta\;$ & $\psi\;$
        & $\varphi\;$ & $\theta\;$ & $\psi\;$ \\
        \midrule
        1 & 0.151 & 0.066 & 0.344 & 0.139 & 0.078 & 0.212
          & 0.152 & 0.066 & 0.325 & 0.139 & 0.078 & 0.207 \\
        2 & 0.177 & 0.076 & 0.372 & 0.200 & 0.087 & 0.328
          & 0.177 & 0.077 & 0.342 & 0.202 & 0.085 & 0.330 \\
        3 & 0.177 & 0.077 & 0.283 & 0.205 & 0.079 & 0.243
          & 0.177 & 0.078 & 0.252 & 0.207 & 0.076 & 0.242 \\
        4 & 0.145 & 0.056 & 0.300 & 0.142 & 0.080 & 0.290
          & 0.145 & 0.056 & 0.276 & 0.142 & 0.074 & 0.289 \\
        5 & 0.169 & 0.064 & 0.378 & 0.136 & 0.068 & 0.255
          & 0.160 & 0.065 & 0.330 & 0.137 & 0.065 & 0.251 \\
        \midrule
        MEAN & 0.164 & 0.068 & 0.335 & 0.165 & 0.078 & 0.265
             & 0.162 & 0.068 & 0.305 & 0.165 & 0.076 & 0.264 \\
        SD   & 0.015 & 0.009 & 0.043 & 0.035 & 0.007 & 0.045
             & 0.015 & 0.009 & 0.039 & 0.036 & 0.007 & 0.047 \\
        \bottomrule
    \end{tabular}
    \par
    \endgroup
\end{figure*}

\Cref{fig:euler} illustrates the roll~$\varphi$, pitch~$\theta$, and yaw angles $\psi$ for vertebrae C3 and C7. The angles are defined using the
ZYX Euler-angle convention. Here, the results of the optical tracking system (dashed) and our new system (solid) are visible.

\Cref{tab:results_rmse_all} contains the deviation of the \gls{esekf} from the marker motion measured by the optical tracking system, quantified as \gls{rmse} for each Euler angle in degrees. Here, the IMU-based system achieves high tracking performance for all rotation axes ($\varphi\;$, $\theta\;$, and $\psi\;$) with average \glspl{rmse} of \ensuremath{0.164^{\circ}}(SD = \ensuremath{0.015^{\circ}}), \ensuremath{0.068^{\circ}} (SD = \ensuremath{0.009^{\circ}}), and \ensuremath{0.335^{\circ}} (SD = \ensuremath{0.043^{\circ}}) over all tests for C3 and average \glspl{rmse} of \ensuremath{0.165^{\circ}}(SD = \ensuremath{0.035^{\circ}}), \ensuremath{0.078^{\circ}} (SD = \ensuremath{0.007^{\circ}}), and \ensuremath{0.265^{\circ}}(SD = \ensuremath{0.045^{\circ}}) for C7. After excluding the first five seconds, the respective \glspl{rmse} decrease to \ensuremath{0.162^{\circ}} (SD = \ensuremath{0.015^{\circ}}), \ensuremath{0.068^{\circ}} (SD = \ensuremath{0.009^{\circ}}), and \ensuremath{0.305^{\circ}} (SD = \ensuremath{0.039^{\circ}}) for C3 and \ensuremath{0.165^{\circ}} (SD = \ensuremath{0.036^{\circ}}), \ensuremath{0.076^{\circ}} (SD = \ensuremath{0.007^{\circ}}), and \ensuremath{0.264^{\circ}} (SD = \ensuremath{0.047^{\circ}}) for C7.

\begin{figure*}[t]
\vspace{0.5\baselineskip}
    \centering
    \begin{subfigure}[t]{0.48\textwidth}
        \centering
        \includegraphics[width=\linewidth]{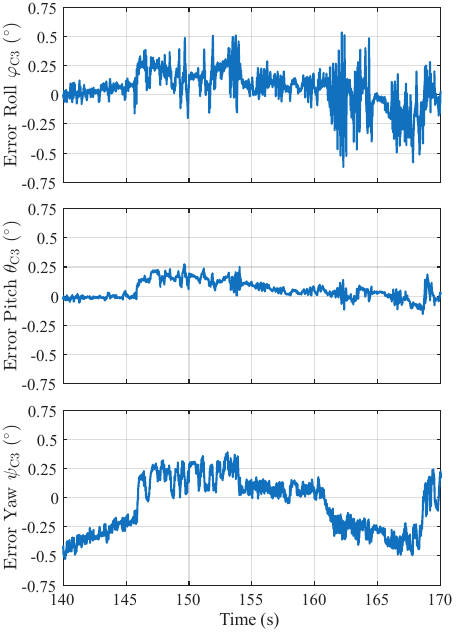}
    \end{subfigure}\hfill
    \begin{subfigure}[t]{0.48\textwidth}
        \centering
        \includegraphics[width=\linewidth]{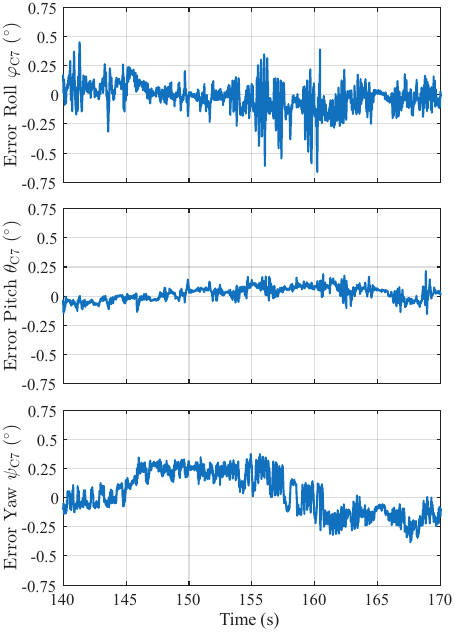}
    \end{subfigure}
    \caption{Segment of \ensuremath{30\,\mathrm{s}} of trial 5. The solid blue line indicates the error between the \gls{esekf} system and the optical tracking system. The error is visualized for each Euler angle across vertebrae C3 and C7.}
    \label{fig:error}
\end{figure*}

In addition, \Cref{fig:error} shows the corresponding orientation errors for C3 and C7. We can see that our new system aligns with the optical tracking system, matching both magnitude and responsiveness with small deviations.

\makeatletter
\setlength{\@dblfptop}{0pt}
\makeatother

\section{DISCUSSION}
As expected, the orientation estimate for $\psi$ was the least accurate, likely due to the zero heading and lack of magnetometer data in our algorithm. While the RMSEs for $\psi$ were larger than those for $\varphi$ and $\theta$ after the first five seconds, they were, on average, under \ensuremath{0.4^{\circ}}, which is within an acceptable range. Additionally, movement about the gravitational axis is the smallest in most experiments, especially compared to $\varphi$, which has a much higher rotational margin.

A convergence phase at the beginning of the experiments leads to initial deviations. The global orientation is assumed to be \ensuremath{-90^{\circ}}, \ensuremath{0^{\circ}}, and \ensuremath{0^{\circ}} for $\varphi\;$, $\theta\;$, and $\psi\;$ respectively, and the \ensuremath{90^{\circ}} offset results from the vertical mounting of the \glspl{imu}. However, due to the skewed installation of the platforms, the actual orientation is not identical and a brief convergence occurs as a result. The respective error is excluded when the first 5 seconds of the experiment are removed, resulting in lower \glspl{rmse}.

During optimization of the tunable variables, the components of $\mat{Q}_b$ were pushed towards 0, indicating that the filter favored a constant bias, and thus the initial gyroscope bias, $\FrV{B}{b}_{\omega,0}$, was calibrated accurately. The values of $V_\text{mag}$ indicate that integrating the angular rate alone does not keep the heading free of drift and that the filter relies on the virtual magnetometer to periodically correct the drift (see Supplementary Materials S3 Table S1). As a consequence, the filter tracks short-term yaw changes but pulls sustained yaw changes back towards the initial zero-heading, so the system can detect permanent displacements only in roll and pitch. Longer experiments may require more drift correction, and as a result, the tuning parameters may differ.

Although the phantom is comparable to the human cervical spine, anatomical deviations exist due to missing surrounding tissue, e.g., muscles and tendons, and even breathing. Hence, future experiments should involve a spine surgeon and quantify the applied forces to assess how closely the phantom loading reflects intraoperative conditions.

\section{CONCLUSION}

The presented measurement platform and filter algorithms can estimate changes in vertebral roll and pitch without magnetometer measurements.
A clinical evaluation of the magnitude of the expected permanent vertebral displacements is required to establish alarm thresholds. Here, further investigation regarding occurring vertebral movements will be carried out. This also includes possible translational movements to determine whether additional sensors are needed.

Future work includes miniaturizing the sensor platform using custom boards and making it self-contained for use in an operating room.

\vspace{\baselineskip}
\section*{Supplementary Materials}
 \par The Supplementary Materials provide the measurement platform and data acquisition, present the full \gls{esekf} formulation, list the filter parameters used for vertebrae C3 and C7, and displays further results.
\par Code and data of this work will be made publicly available after acceptance and are already provided here for review: \url{https://github.com/rwth-irt/Spine-Displacement-ES-EKF}.

\vspace{\baselineskip}
\section*{Acknowledgment}
\par The authors thank Robin Taborsky, Susanne Rütten, and Kristoffer Kußmann for their support in building the phantom prototype. The authors also thank Kirsten Voss for her contributions to the project and to the initial manuscript draft.

\bibliographystyle{ieeetr}
\bibliography{EMBC}

\end{document}


\twocolumn[
\begin{@twocolumnfalse}
\thispagestyle{fancy}   
\vspace*{0.5cm}

\textbf{\LARGE{Supplementary Materials}}\\
\\
\medskip\Large{Inertial Sensor-Based Estimation of Vertebral Orientation Changes for Image-Guided Spinal Surgery\vspace{0.25cm}}\\
\normalsize{Tim Redick, Christina Kohler, Tanner Jones, Thomas Hornig, Maximilian Praster, Hans Clusmann, Heike Vallery, Maike Stemmler*, and Christian Blume}
	\vspace*{0.5cm}
\end{@twocolumnfalse}
]	

\section*{S1. Measurement Platform and Data Acquisition}

\begin{figure}[htb]
    \centering
    \begin{subfigure}[b]{0.48\columnwidth}
    \centering
\captionsetup{width=0.48\columnwidth,margin={0.39\columnwidth,0mm}}%
     \includegraphics[width=4cm]{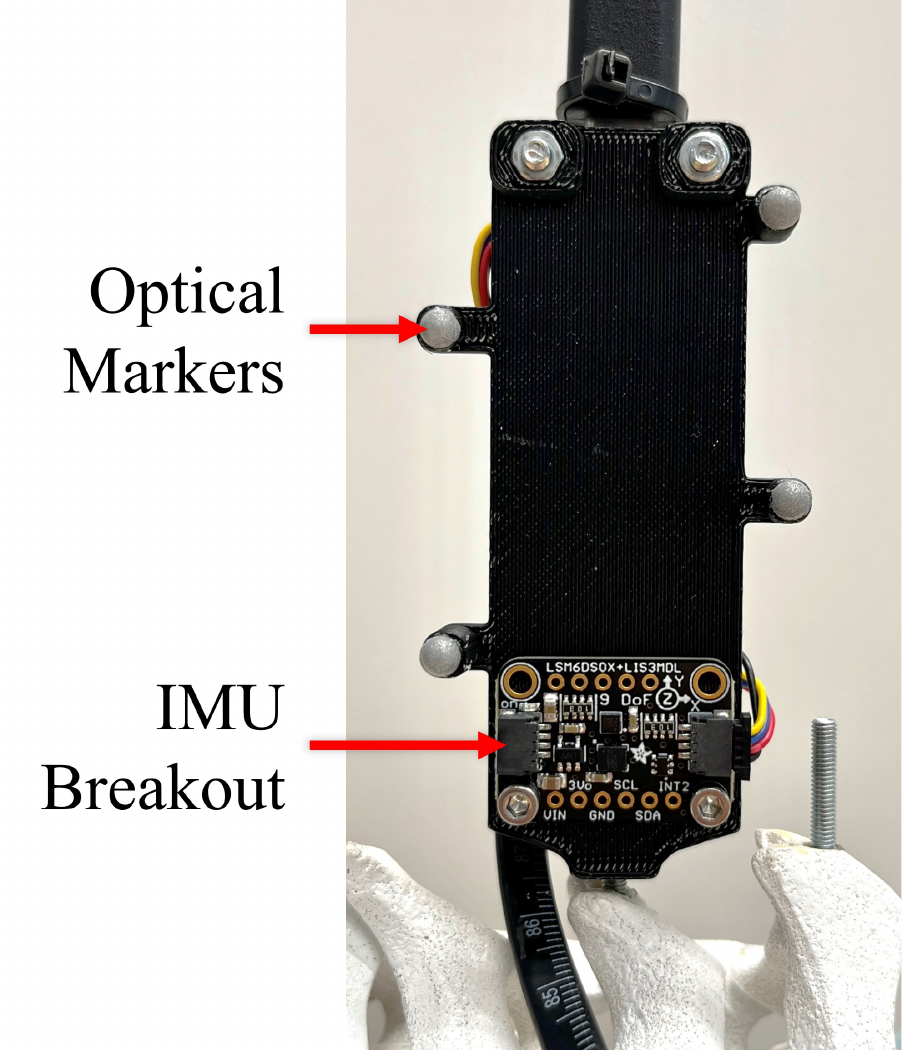}
     \subcaption{Front side.}
     \label{subfig:front}
    \end{subfigure}
     \begin{subfigure}[b]{0.48\columnwidth}
\captionsetup{width=0.1\columnwidth,margin={-0.45\columnwidth,0mm}}%
        \centering
     \includegraphics[width=4.63cm]{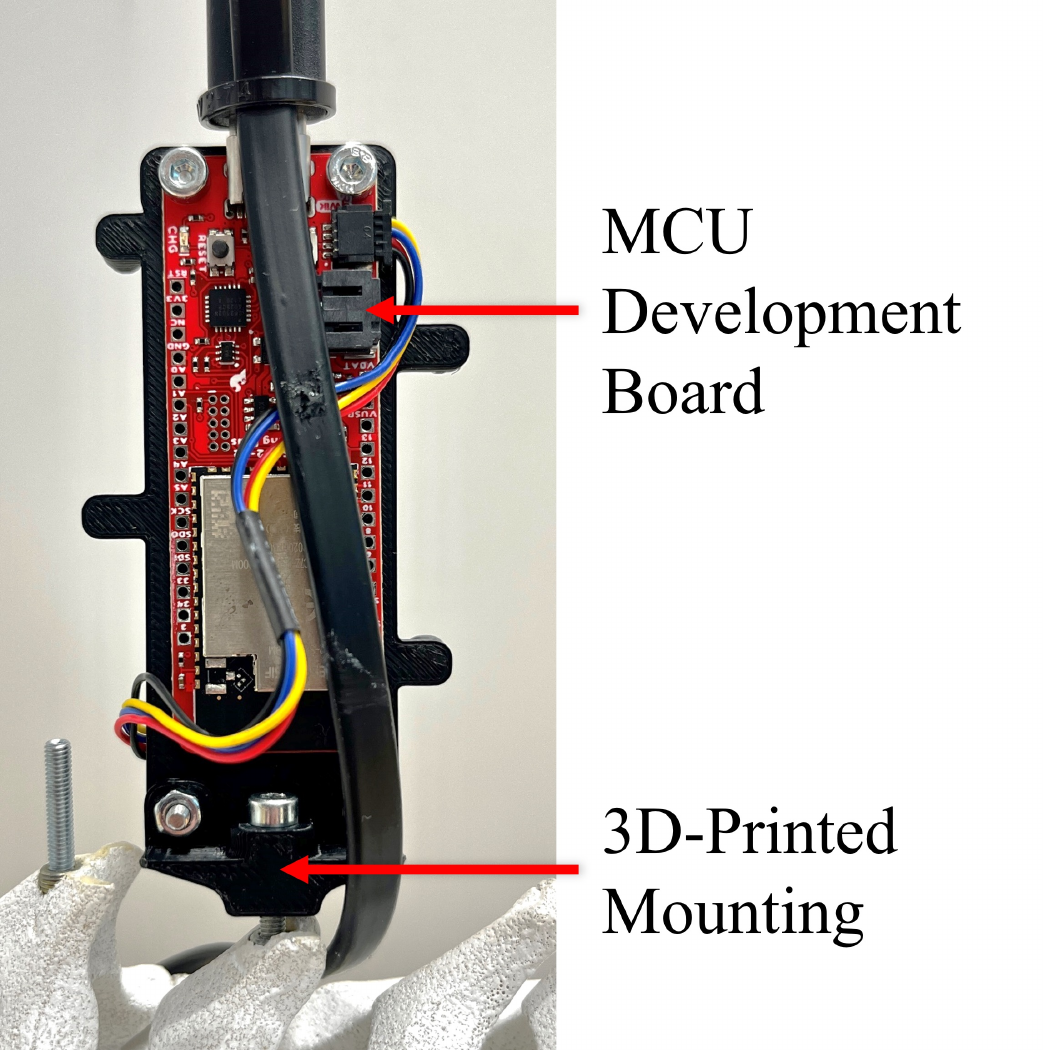}
     \caption{Back side.}
     \label{subfig:back}
    \end{subfigure}
    \caption{Measurement platform mounted to the vertebra phantom. (a) Front side with the \gls{imu} board mounted on the 3D-printed structure. (b) Back side with the \gls{mcu}, which reads and transmits the raw sensor signals. The arrangement separates the sensing unit from the communication and processing unit, placing the \gls{imu} close to the mechanical interface and keeping the \gls{mcu} accessible. The reflective markers provide a ground-truth reference via optical tracking.}
    \label{fig:platform}
\end{figure}

We developed a measurement platform consisting of an \gls{imu}, a \gls{mcu} and a 3D-printed mounting structure, see \cref{fig:platform}. The platform has a prototypical design, but its size allows fixation to a spinal vertebra phantom with a single screw. The \gls{imu} (\cref{subfig:front}) combines an \emph{LSM6DSOX} accelerometer and gyroscope with a \emph{LIS3MDL} magnetometer on a breakout board from \emph{Adafruit} (New York City, USA). To avoid relying on magnetic field measurements that may be distorted by nearby ferromagnetic instruments and equipment in the operating room, we did not use magnetometer data. An \emph{ESP32-S2 WROOM} \gls{mcu} from \emph{SparkFun} (Niwot, Colorado, USA) reads the raw signals from the IMU (\cref{subfig:back}). The \gls{mcu} packages the raw sensor data into \gls{ros} messages and transmits them to a host machine via a USB connection using \emph{rosserial}. Both the \gls{mcu} and \emph{rosserial} also support Wi-Fi, to be used in the future for wireless communication. 

The host machine was a laptop with an \emph{Intel i7-7700HQ} (Santa Clara, California, USA) processor and \ensuremath{16\,\mathrm{GB}} of memory.
This machine processes the \gls{mcu}'s messages in MATLAB using an \gls{esekf}. We connected an \emph{OptiTrack V120:Duo} visual tracking system from \emph{NaturalPoint} (Corvallis, OR, USA) to the \gls{ros} network. 

We attached reflective markers to the platform to provide reference measurements of the \gls{imu} orientation.

\section*{S2. Error-State Extended Kalman Filter}

Our notation follows Vallery and Schwab \cite{Vallery2022AdvancedDynamics}. The inertial \gls{ned} triad $\Fr{N}$ comprises the unit vectors $\hat{\boldsymbol{n}}_1$, $\hat{\boldsymbol{n}}_2$, $\hat{\boldsymbol{n}}_3$ pointing north, east, and down. The \gls{imu}-fixed triad $\Fr{B}$ consists of the unit vectors $\uvec{b}_1$, $\uvec{b}_2$, $\uvec{b}_3$ along the sensor axes. A rotation matrix $\RM{N}{R}{B}$ maps components of a vector $\vec{r} $ from $\Fr{B}$ to $\Fr{N}$, so $\RM{N}{R}{B}\FrV{B}{r}=\FrV{N}{r}$. 

At time step $k$, the nominal state is
\begin{equation}
    \state_k =
    \begin{bmatrix}
        \quat_k \\
        \bias_{\omega,k}
    \end{bmatrix},
\end{equation}
where $\quat_k = [q_{w,k} \; q_{x,k} \; q_{y,k} \; q_{z,k}]\tran$ denotes the unit quaternion in Hamilton convention that parametrizes $\RM{N}{R}{B}(\quat_k)$, and $\bias_{\omega,k} \in \real^3$ denotes the gyroscope bias.

The nominal state deviates from the true state because the propagation model uses noisy measurements and neglects unmodeled dynamics. The \gls{esekf} represents this deviation with the error state 
\begin{equation}
    \errstate_k =
    \begin{bmatrix}
        \errang_k \\
        \errbias_{\omega,k}
    \end{bmatrix},
\end{equation}
where $\errang_k \in \real^3$ denotes the small global angular error in $\Fr{N}$, and $\errbias_{\omega,k} \in \real^3$ denotes the gyroscope-bias error. The exponential map relates the angular error to the error quaternion, $\delta\quat_k = \Exp\{\errang_k\}$, while the bias error enters additively. This minimal representation avoids the unit norm constraint of quaternions and simplifies the calculation of the Jacobians.

\subsection*{Kalman Prediction Step}
The prediction step propagates the nominal state from the corrected state at time step $k$ to the predicted state at time step $k+1$.The superscript $\bullet^-$ and $\bullet^+$  mark predicted quantities and corrected quantities, respectively. Each filter iteration processes one gyroscope sample and one accelerometer sample. The gyroscope sample drives the prediction and the accelerometer sample drives the subsequent correction. The gyroscope provides the measured angular velocity $\angrate_{\idxmeas,k}$ in $\Fr{B}$. As the gyroscope bias also refers to $\Fr{B}$, we multiply the nominal quaternion by the incremental rotation from the right,
\begin{equation}
    \quat_{k+1}^- =
    \quat_k^+ \otimes
    \Exp \left\{ \left(\angrate_{\idxmeas,k} - \bias_{\omega,k}^+\right) \dt \right\},
    \label{eq:nominal_orientation_prediction}
\end{equation}
and normalize $\quat_{k+1}^-$ to unit length. Here, $\otimes$ denotes the quaternion product, $\Exp\{\bullet\}$ denotes the exponential map from rotation vectors to unit quaternions, and $\dt$ denotes the sampling time. The nominal gyroscope bias remains constant during the prediction, $\bias_{\omega,k+1}^- = \bias_{\omega,k}^+$.

The error state evolves the discrete error-state dynamics 
\begin{equation}
    \errstate_{k+1}^- =
    f(\state_k^+,\errstate_k^+) =
    \begin{bmatrix}
        \errang_k^+ - \RNB{\quat_k^+} \, \errbias_{\omega,k}^+ \, \dt \\
        \errbias_{\omega,k}^+
    \end{bmatrix},
    \label{eq:motion}
\end{equation}
in which the rotation matrix $\RNB{\quat_k^+}$ maps the bias error from $\Fr{B}$ into $\Fr{N}$, the triad of the global angular error.

The standard \gls{ekf} recursion predicts the error-state covariance with
\begin{equation}
    \covariance_{k+1}^- =
    \mat{F}_k \, \covariance_k^+ \, \mat{F}_k\tran + \mat{Q},
    \label{eq:covariance_prediction}
\end{equation}
where $\covariance_k^+$ denotes the corrected error-state covariance and $\mat{Q} = \operatorname{diag}(Q_{\theta,1}, Q_{\theta,2}, Q_{\theta,3}, Q_{b,1}, Q_{b,2}, Q_{b,3})$ describes the constant discrete process noise covariance with the variances of the angular-error and bias-error components. 

The state-transition matrix results from the Jacobian of \cref{eq:motion}:
\begin{equation}
    \mat{F}_k =
    \left.
    \frac{\partial f}{\partial \errstate_k^+}
    \right\rvert_{\state_k^+}
    =
    \begin{bmatrix}
        \identity_3 & -\RNB{\quat_k^+}\,\dt \\
        \zeros & \identity_3
    \end{bmatrix},
    \label{eq:state_transition_matrix}
\end{equation}
where $\identity_3$ denotes the $3 \times 3$ identity matrix and $\zeros$ a zero matrix of matching size \cite{solaQuaternionKinematicsErrorstate2012}.

\subsection*{Measurement Model}
We form the measurement vector from the accelerometer measurement $\FrV{B}{z}_{\idxacc,k+1}$ and the virtual magnetometer measurement $\FrV{B}{z}_{\idxmag,k+1}$, both in $\Fr{B}$,
\begin{equation}
    \vec{z}_{k+1} =
    \begin{bmatrix}
        \FrV{B}{z}_{\idxacc,k+1} \\
        \FrV{B}{z}_{\idxmag,k+1}
    \end{bmatrix}.
\end{equation}

We predict the corresponding measurements from the predicted nominal state,
\begin{equation}
    \begin{aligned}
    \vec{h}_{k+1}^-
    &=
    h(\state_{k+1}^-)
    =
    \begin{bmatrix}
        \FrV{B}{h}_{\idxacc,k+1}^- \\
        \FrV{B}{h}_{\idxmag,k+1}^-
    \end{bmatrix}
    \\
    &=
    \begin{bmatrix}
        \RBN{\quat_{k+1}^-} \left(-g\,\down\right) + \FrV{B}{b}_{\idxacc} \\
        \RBN{\quat_{k+1}^-} \, \north
    \end{bmatrix},
    \end{aligned}
    \label{eq:measure_model}
\end{equation}
where $g$ denotes the gravitational acceleration and $\FrV{B}{b}_{\idxacc} \in \real^3$ denotes the constant acceleration bias. The first component transforms the negative gravity vector $-g\hat{\boldsymbol{n}}_3$ from $\Fr{N}$ into $\Fr{B}$. 
The second component transforms the global north direction $\hat{\boldsymbol{n}}_1$ from $\Fr{N}$ into $\Fr{B}$.

\subsection*{Virtual Heading Measurement}

Let $\psi$ denote the heading angle of the horizontal projection of the first \gls{imu} axis, computed from the corrected orientation $\quat_k^+$ and measured from $\hat{\boldsymbol{n}}_1$ about $\hat{\boldsymbol{n}}_3$. The virtual heading measurement is
\begin{equation}
    \FrV{B}{z}_{\idxmag,k+1}
    =
    \FrVu{B}{\vec{h}}_{\idxmag,k+1}^-
    -
    \RBN{\quat_{k+1}^-}
    \RHN
    \north .
    \label{eq:virtual_mag_measurement}
\end{equation}
 
The Kalman gain follows from the predicted error-state covariance and the measurement Jacobian $\mat{H}_{k+1}$,
\begin{equation}
    \mat{K}_{k+1}
    =
    \covariance_{k+1}^-
    \mat{H}_{k+1}\tran
    \left(
        \mat{H}_{k+1}
        \covariance_{k+1}^-
        \mat{H}_{k+1}\tran
        +
        \mat{V}
    \right)^{-1},
    \label{eq:kalman_gain}
\end{equation}
where $\mat{V} = \operatorname{diag}(V_{\idxacc,1}, V_{\idxacc,2}, V_{\idxacc,3}, V_{\idxmag}, V_{\idxmag}, V_{\idxmag}) \in \real^{6 \times 6}$ denotes the constant measurement-noise covariance. We tuned $V_{\idxmag}$ together with the process-noise covariance.

Since the \gls{esekf} estimates the error state instead of the nominal state as in the standard \gls{ekf}, we need to compute the measurement Jacobian with the chain rule:
\begin{equation}
    \mat{H}_{k+1}
    =
    \left.
    \frac{\partial h}{\partial \state_{k+1}^-}
    \right\rvert_{\state_{k+1}^-}
    \left.
    \frac{\partial \state_{k+1}^-}{\partial \errstate_{k+1}^-}
    \right\rvert_{\state_{k+1}^-}.
    \label{eq:meas_jacobian}
\end{equation}
We use the derivative expressions from Solà et al. \cite{solaQuaternionKinematicsErrorstate2012} and provide the implementation in the supplementary code.

We update the error state using the standard \gls{ekf} formulation,
\begin{equation}
    \errstate_{k+1}^+ =
    \errstate_{k+1}^- +
    \mat{K}_{k+1} \left( \vec{z}_{k+1} - \vec{h}_{k+1}^-\right).
    \label{eq:error_state_update}
\end{equation}

The same measurement Jacobian updates the error-state covariance and we get the corrected covariance before the reset,
\begin{equation}
    \bar{\covariance}_{k+1}^+
    =
    \left(
        \identity_6
        -
        \mat{K}_{k+1}
        \mat{H}_{k+1}
    \right)
    \covariance_{k+1}^-,
    \label{eq:covariance_update_before_reset}
\end{equation}
where $\identity_6$ denotes the $6 \times 6$ identity matrix.

We inject the corrected error state into the nominal state to keep the error state close to zero. This injection improves the linearization in the next iteration. According to the global error convention, the error quaternion multiplies the nominal quaternion from the left,
\begin{equation}
    \quat_{k+1}^+
    =
    \Exp
    \left\{
        \errang_{k+1}^+
    \right\}
    \otimes
    \quat_{k+1}^- ,
    \label{eq:quaternion_injection}
\end{equation}
and the bias error adds to the gyroscope bias,
\begin{equation}
    \bias_{\omega,k+1}^+
    =
    \bias_{\omega,k+1}^-
    +
    \errbias_{\omega,k+1}^+ .
    \label{eq:bias_injection}
\end{equation}

After the injection, we reset the error-state estimate to zero,
\begin{equation}
    \errstate_{k+1}^+
    \leftarrow
    \vec{0}.
    \label{eq:error_state_reset}
\end{equation}

The reset changes the covariance because it changes the error state coordinates. 
We account for this change with the reset Jacobian
\begin{equation}
    \mat{G}_{k+1}
    =
    \begin{bmatrix}
        \identity_3
        +
        \frac{1}{2}\,
        \errangtilde_{k+1}^+
        &
        \zeros
        \\
        \zeros
        &
        \identity_3
    \end{bmatrix},
    \label{eq:reset_jacobian}
\end{equation}
where $\errangtilde_{k+1}^+$ denotes the tilde matrix of $\errang_{k+1}^+$, such that $\errangtilde_{k+1}^+\,\vec{u} = \errang_{k+1}^+ \times \vec{u}$ for any vector $\vec{u}$. We evaluate $\mat{G}_{k+1}$ with $\errang_{k+1}^+$ before the reset.

Applying $\mat{G}_{k+1}$ yields the final corrected covariance,
\begin{equation}
    \covariance_{k+1}^+
    =
    \mat{G}_{k+1}
    \bar{\covariance}_{k+1}^+
    \mat{G}_{k+1}\tran .
    \label{eq:covariance_reset}
\end{equation}

\section*{S3. Calibration and Tuning}\label{sec:parameter_tuning}
\Cref{tab:filter_parameters} lists the filter setting. Both filters use the initial orientation
$\quat_0$ defined in Section~II-C of the main manuscript and the initial error-state
covariance~$\covariance_0$.

\begin{table*}[!t]
    \centering
    \vspace{\baselineskip}
    \caption{Filter parameters}
    \label{tab:filter_parameters}
    \begin{tabular}{llll}
        \toprule
        Parameter & Value C3 & Value C7 & Unit\\
        \midrule
        $\Delta t$ & $1/120.48$ & $1/120.48$ & $\mathrm{s}$  \\
        $g$ & $9.81085$ & $9.81085$ & $\mathrm{m/s^2}$ \\
        $\covariance_0$ & $\zeros$ & $\zeros$ & -- \\
        $\FrV{B}{b}_{\omega,0}$ & $[1.83 \;\; 2.56 \;\; 0.23]\tran \times 10^{-3}$ & $[5.11 \;\; -2.98 \;\; 7.39]\tran \times 10^{-3}$ & $\mathrm{rad/s}$ \\
        $\FrV{B}{b}_{\idxacc}$ & $[-0.28 \;\; -0.09 \;\; -0.07]\tran$ & $[-0.04 \;\; -0.10 \;\; 0.34]\tran$ & $\mathrm{m/s^2}$ \\
        $V_{\idxacc,1}$ & $8.91 \times 10^{-5}$ & $1.14 \times 10^{-4}$ & $\mathrm{m^2/s^4}$  \\
        $V_{\idxacc,2}$ & $1.17 \times 10^{-4}$ & $9.48 \times 10^{-5}$ & $\mathrm{m^2/s^4}$ \\
        $V_{\idxacc,3}$ & $1.15 \times 10^{-4}$ & $1.34 \times 10^{-4}$ & $\mathrm{m^2/s^4}$  \\
        $V_{\idxmag}$ & $9.82 \times 10^{-7}$ & $1.07 \times 10^{-6}$ & -- \\
        $Q_{\theta,1}$ & $1.40 \times 10^{-11}$ & $6.80 \times 10^{-11}$ & $\mathrm{rad^2}$ \\
        $Q_{\theta,2}$ & $2.00 \times 10^{-11}$ & $1.55 \times 10^{-11}$ & $\mathrm{rad^2}$ \\
        $Q_{\theta,3}$ & $2.00 \times 10^{-13}$ & $2.00 \times 10^{-13}$ & $\mathrm{rad^2}$ \\
        $Q_{b,1}$ & $7.50 \times 10^{-13}$ & $1.00 \times 10^{-20}$ & $\mathrm{rad^2/s^2}$ \\
        $Q_{b,2}$ & $1.15 \times 10^{-18}$ & $1.00 \times 10^{-20}$ & $\mathrm{rad^2/s^2}$ \\
        $Q_{b,3}$ & $1.00 \times 10^{-20}$ & $1.00 \times 10^{-20}$ & $\mathrm{rad^2/s^2}$ \\
        \bottomrule
    \end{tabular}
\end{table*}

\begin{figure*}[!h]
\vspace{0.5\baselineskip}
    \centering
        \includegraphics[width=\linewidth]{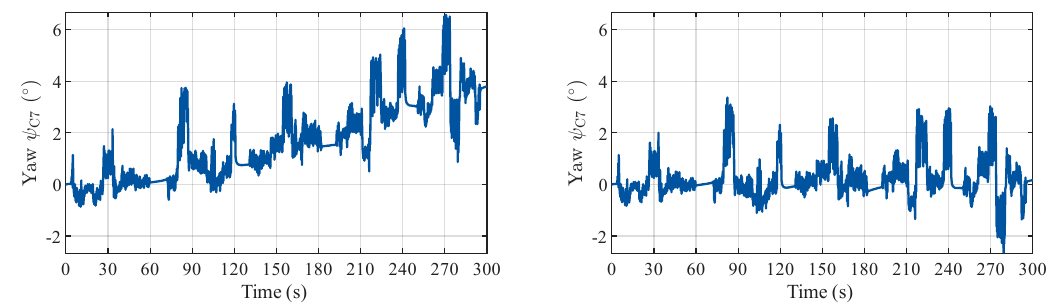}
    \caption{Effect of the virtual magnetometer on heading drift correction during trial 5. Left plot: heading estimate of the \gls{esekf} system without the use of the virtual magnetometer. Right plot: same results but with the use of the virtual magnetometer.}
    \label{fig:yaw_drift}
\end{figure*}

\section*{S4. Heading Drift Correction}\label{sec:drift_correction}
\cref{fig:yaw_drift} illustrates the impact of the virtual magnetometer on correction of heading drift. Without the use of the virtual magnetometer, the heading estimate steadily drifts during the trial. When the virtual magnetometer is used, the estimate is pulled back towards the fixed heading (\ensuremath{0^{\circ}}), thereby correcting the drift.

\bibliographystyle{ieeetr}
\bibliography{EMBC}